\documentclass[12pt, a4paper, twoside]{article}

\usepackage[margin=2.5cm]{geometry}
\usepackage[utf8]{inputenc}
\usepackage[english]{babel}
\usepackage{abstract}
\usepackage{multirow}
\usepackage{booktabs}
\usepackage{amsmath}
\usepackage{fancyhdr}
\usepackage{helvet}
\usepackage{csquotes}
\usepackage{graphicx}
\usepackage{blindtext}
\usepackage{parskip}
\usepackage{etoolbox}

\usepackage{authblk}      
\usepackage{hyperref}     
\usepackage{orcidlink}    

\hypersetup{
    colorlinks=true,
    linkcolor=blue,
    citecolor=blue,
    urlcolor=blue
}

\usepackage[
  style=numeric,
  sorting=none,
  sortcites=true
]{biblatex}

\title{\textbf{$\text{MgF}_2$ metaoptics for FUV applications \\}}

\author[*1,2]{Marta Padovani \orcidlink{0009-0009-6274-7277}}
\author[*3]{Giuseppe E. Lio \orcidlink{0000-0002-8925-7202}}
\author[2]{Alain J. Corso \orcidlink{0000-0003-0378-9249}}
\author[1]{Marco Santagiustina \orcidlink{0000-0002-0296-2225}}
\author[1,2,$\dagger$]{Maria G. Pelizzo \orcidlink{0000-0002-1383-6750}}

\affil[1]{\small Dipartimento di Ingegneria dell'Informazione, Università degli Studi di Padova, Via G. Gradenigo 6/B, 35131 Padova, Italy}
\affil[2]{\small Consiglio Nazionale delle Ricerche, Istituto di Fotonica e Nanotecnologie (CNR - IFN), Via Trasea 7, 35131 Padova, Italy}
\affil[3]{\small Dipartimento di Fisica E. Fermi, Università di Pisa, Largo Bruno Pontecorvo 3, 56127, Pisa, Italy}
\affil[$\dagger$]{\small Università di Padova, Centro di Ateneo di Studi e Attività Spaziali (CISAS), via Venezia, 15, 35131 Padova, Italy}
\affil[*]{\small Corresponding author(s): \href{mailto:marta.padovani@unipd.it}{marta.padovani@unipd.it}, \href{mailto:giuseppe.lio@unipi.it}{giuseppe.lio@unipi.it}}

\date{}

\begin{document}

\maketitle

\begin{abstract}
Optical metasurfaces enable arbitrary wavefront shaping through subwavelength resonators and offer ultra-thin alternatives to conventional refractive optics. Extending their operation into the Far-Ultraviolet (FUV) regime, however, remains severely constrained by tight nanofabrication tolerances and intrinsic material absorption. In this work, we numerically demonstrate the potential of nanostructured $\mathrm{MgF}_2$ layers and membranes deposited on $\mathrm{MgF}_2$ bulk to design FUV chromatic and broadband achromatic metalenses. Operating in a range of wavelengths  from $120~\mathrm{nm}$ to $150~\mathrm{nm}$ with high structural stability, this architecture effectively mitigates both chromatic dispersion and the high losses usually encountered at such short wavelengths with bulky transmissive optics, enabling cutting-edge operation in the FUV. 
\end{abstract}

\section{Introduction}

The far-ultraviolet (FUV) range between 120 nm and 150 nm is one of the most informative spectral windows for observing the Sun, planetary atmospheres and the near-Earth space environment \cite{Antonucci2020_Metis, Rochus2020_EUI}. This band hosts the hydrogen Lyman-$\alpha$ (Ly-$\alpha$) line at 121.6 nm, used to probe the solar atmosphere, from the chromosphere to the corona \cite{Antonucci2020_Metis, Rochus2020_EUI, wilhelm2004}, and planetary exospheres \cite{Quemerais2020}. It also includes the atomic oxygen emissions at 130.4 nm and 135.6 nm, used in thermospheric and ionospheric imaging \cite{Mende2017_FUV, Paxton2017}, and lines such as Si IV at 139.4/140.3 nm, which probe the solar transition region \cite{DePontieu2014IRIS}. Beyond natural sources, FUV radiation is artificially generated by gas-discharge lamps, excimer lamps, laser-based sources that rely on harmonic generation, and synchrotron facilities. These sources support a
broad range of laboratory applications, including VUV spectroscopy,
photochemistry, and experimental studies of materials \cite{Diffey2002, Zhao2021uv}.

The main limitation in this spectral range is the insufficiency of transparent materials, which leaves very few options for transmissive optics \cite{LOPEZREYES2023158455, SamsonEderer2000}. In fact, within the full FUV range ($100~\mathrm{nm}$ -- $200~\mathrm{nm}$), photon energies ($6.2~\mathrm{eV}$--$12.4~\mathrm{eV}$) exceed the fundamental energy gap of virtually all solid-state dielectrics; therefore, high-efficiency transmission in this regime is restricted to a limited class of wide-bandgap halides \cite{LOPEZREYES2023158455}. For example, lithium fluoride ($\mathrm{LiF}$), magnesium fluoride ($\mathrm{MgF_2}$), and calcium fluoride ($\mathrm{CaF_2}$) exhibit transmission cutoffs at approximately $105~\mathrm{nm}$, $115~\mathrm{nm}$ and $125~\mathrm{nm}$, respectively \cite{Laufer1965_Effect,Rodriguez-deMarcos:17, Laporte:83}.
LiF is hygroscopic, which compromises its long-term stability and complicates its handling during ground operations. CaF$_2$ absorbs Ly-$\alpha$ and is commonly used as a filter to suppress it \cite{Mende2017_FUV, Paxton2017}, so it is excluded whenever Ly-$\alpha$ is the signal of interest. MgF$_2$ therefore offers the most viable trade-off: it transmits Ly-$\alpha$ efficiently, it is chemically and mechanically robust, and it has a long history in space instrumentation, for instance as the protective overcoat of Al mirrors optimized for the FUV \cite{Larruquert2018, Quijada2014} or as substrates for filters working in the FUV.

Although MgF$_2$ is a promising material for many FUV applications, it also has severe limitations. First, its normal dispersion is very large near the absorption edge: the ordinary index drops from 1.73 at 120 nm to 1.48 at 150 nm \cite{Rodriguez-deMarcos:17}, so the focal length of a singlet varies by about 40\% across the band. Such chromatic dispersion is currently challenging to compensate since the lack of transparent materials with sufficiently different dispersion makes classical achromatic doublets impractical. Furthermore, transmission decreases rapidly as the wavelength approaches the cutoff, penalizing thick optical components \cite{SamsonEderer2000, Rodriguez-deMarcos:17}. For these reasons, most current FUV instruments employ reflective systems, which are intrinsically achromatic and highly efficient thanks to the high reflectance of protected-Al coatings \cite{Larruquert2018, Quijada2014, Beasley:04}. However, their folded geometries make some instrument architectures difficult to implement \cite{Haughton25, Calcines2024}.

Metasurfaces open new opportunities for transmissive optics, with local control over the optical response. These are arrays of subwavelength scatterers, called meta-atoms, that impart a spatially varying phase to the transmitted wavefront \cite{Yu2011, Kuznetsov2024, Khorasaninejad2017}. Engineering the phase response of each meta-atom allows independent control over phase and group delay (GD), enabling many different optical functions, including achromatic focusing, to be synthesized in a single thin planar element \cite{Presutti:20, Chen2018_Broadband, McClung2020_Atwill}.
Most metalens demonstrations have targeted the visible and infrared wavelengths, but in recent years the approach has been progressively extended to shorter wavelengths. Broadband achromatic metalenses have been proposed in the deep ultraviolet, down to the UVC band (200–280 nm) \cite{fang2025polarization, Manchen2019}. FUV metasurfaces were first demonstrated through nonlinear frequency conversion, generating and focusing FUV light from longer-wavelength excitation \cite{Semmlinger2018, Tseng2022}, while linear FUV metasurfaces have only recently been reported, including a transmissive metalens at 175 nm \cite{Martins2025} and geometric-phase elements for structured-light manipulation \cite{Diao:26}. The approach has even been extended to the extreme ultraviolet, where a metalens made of holes in a silicon membrane focuses 50 nm radiation by vacuum guiding \cite{Ossiander2023}, showing that transmissive metaoptics can operate where conventional refractive optics are not available. To the best of our knowledge, however, achromatic focusing in the FUV, which requires dedicated group-delay engineering, remains largely unexplored at wavelengths below SiO$_2$ cutoff.

In this work, a nanostructured MgF2-based platform for FUV metalenses operating in the 120–150 nm range has been numerically investigated. Thin MgF2 films can be grown by atomic layer deposition with good optical quality \cite{Sugai2024, hennessy2014}; moreover, hole-type meta-atoms in a continuous film are mechanically more stable than free-standing pillars and, as in the EUV metalens of Ref.~\cite{Ossiander2023}, can be extended to suspended membranes. Chromatic metalenses based on circular holes in a 200 nm-thick layer achieve diffraction-limited focusing at Ly-$\alpha$, with about 53\% of the incident power within the Airy disk. However, circular holes do not provide enough GD for broadband operation. Elliptical holes increase the available GD at the cost of a polarization-dependent response: for linearly polarized light, a single 134 nm-thick layer allows achromatic focusing at f/60, while a suspended bilayer membrane extends the usable GD to about 2 fs. In this way, achromatic metalenses at f/30 and f/15 can be obtained; at f/15 the chromatic focal drift is reduced by 67\% and falls within the depth of focus. These results confirm in the FUV the bandwidth–f-number criterion~\cite{Presutti:20}: for a 70 µm aperture over a 30 nm band, dispersion engineering becomes necessary only below f/\# $\approx$ 29, while above this threshold polarization-independent circular-hole designs are expected to be sufficient.

\section{Methods}
\label{sec:methods}

\begin{figure}[h!]
    \centering
    \includegraphics[width=0.8\linewidth]{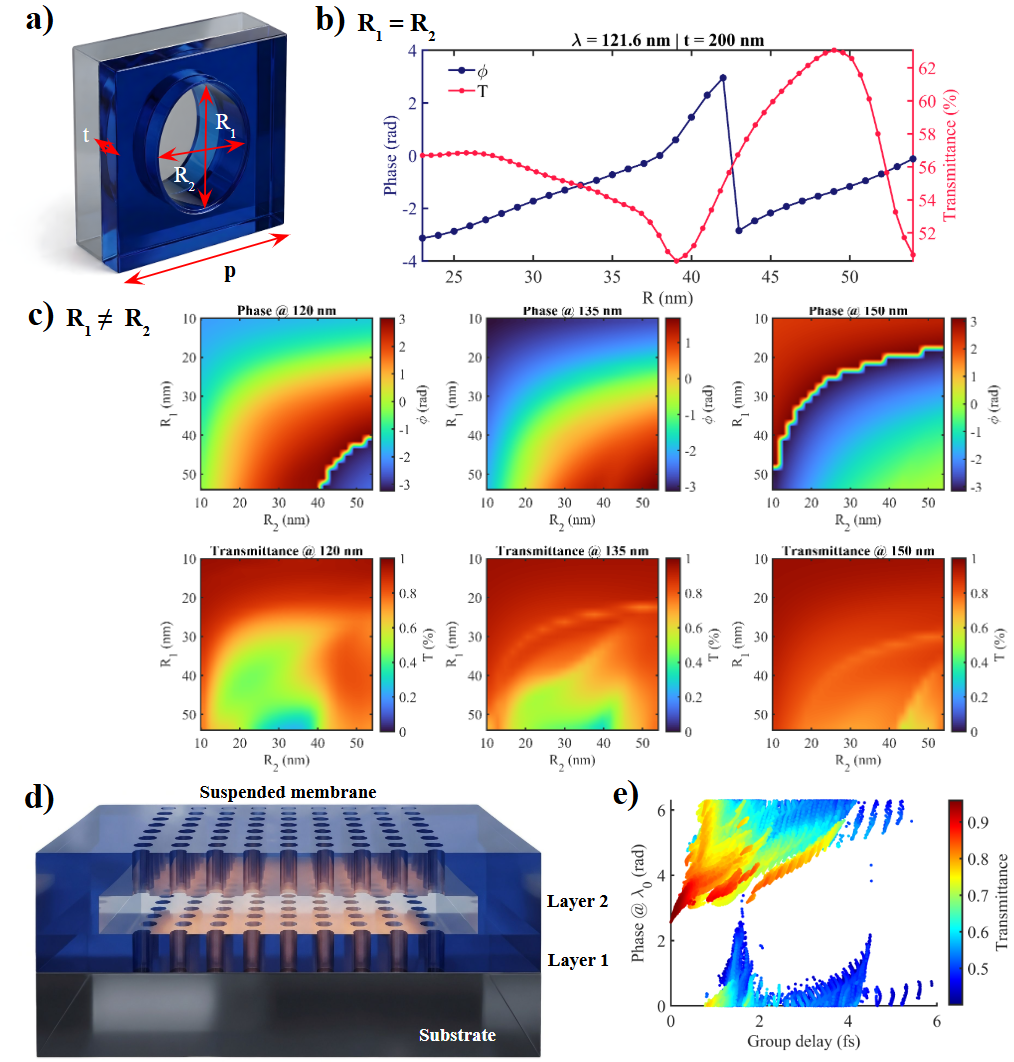}
    \caption{\small a) sketch of the unit-cell with its relevant parameters: $t$ is the layer thickness, $p$ is the unit-cell lateral dimension, $r_1,r_2$ are the two radii of the nano-holes, which can have a circular or elliptical cross-section; b) circular hole LUT at 121.6 nm of wavelength for a layer thickness of 200 nm; c) achromatic single layer metalens LUTs covering the full bandwidth of compensation for elliptical holes excited at 120, 135 and 150 nm of wavelength for a layer thickness of 134 nm; d) sketch of the suspended membrane bilayer achromatic metalens platform, where two 134 nm layers are separated by a 54 nm air gap; e) raw (unfiltered) LUT of the cumulative group delay provided by the bilayer design; the $R^2 \geq 0.97$ linearity mask restricts the usable GD to $\approx 2$ fs }
    \label{fig:luts}
\end{figure}

The optical response of the MgF$_2$ meta-atoms (Figure \ref{fig:luts}a) was investigated through electromagnetic simulations: FEM (COMSOL) 3D periodic simulations of unit-cells (Figure S1 of SI) hosting circular holes, assuming a refractive index $n = 1.7 + i0.018$ at $\lambda = 121.6 \; \mathrm{nm}$ for MgF$_2$ \cite{Rodriguez-deMarcos:17}, and Rigorous Coupled-Wave Analysis (RCWA) using RETICOLO for single and bi-layer elliptical hole unit-cells \cite{hugonin2021light, lio2023engineering, zhou2018}. For COMSOL simulations, a single unit-cell with pitch $p = 120 \;\mathrm{nm}$ was modeled with the Wave Optics Module frequency domain full wavelength setup, imposing a normally incident plane wave and varying the 200 nm thick MgF$_2$ layer hole from 22 nm to 54 nm of radius. 
For RCWA simulations, each meta-atom was modeled as a 134 nm-thick MgF$_2$ unit cell  with pitch $p = 120\;\mathrm{nm}$, featuring an elliptical aperture with both radii  spanning from 10 nm to 54 nm, on top of a semi-infinite (lossless) MgF$_2$ substrate. The unit 
cells were illuminated by normally incident, TM-polarized plane waves impinging from the substrate side, and the amplitude of the zero-order transmitted field was collected in the air region above the metasurface. The complex refractive index $\tilde{n} = n + ik$ of the 134 nm-thick MgF$_2$ film and the refractive index of the bulk substrate were taken at the tabulated wavelengths reported 
in Table~\ref{tab:nk} \cite{Rodriguez-deMarcos:17, Laporte:83} and interpolated over the simulated spectral range using a 
shape-preserving piecewise cubic Hermite (PCHIP) scheme. Material dispersion is thus 
evaluated at every simulated wavelength, including the points $\lambda \pm \delta\lambda$ 
($\delta\lambda = 0.5$ nm) used to compute the group delay through a central-difference 
derivative of the transmitted phase, 
$\tau_g = -\frac{\lambda^2}{2\pi c}\,\frac{\partial\varphi}{\partial\lambda}$.

\begin{table}[h]
\centering
\caption{Optical constants of MgF$_2$ used in the RCWA simulations: 134 nm-thick film 
($n$, $k$) and bulk substrate ($n_{\mathrm{sub}}$ c-cut substrate, ordinary index). Intermediate values were obtained 
by PCHIP interpolation.}
\label{tab:nk}
\begin{tabular}{cccc}
\hline
$\lambda$ (nm) & $n_{\mathrm{film}}$ & $k_{\mathrm{film}}$ & $n_{\mathrm{sub}}$ \\
\hline
120 & 1.6878 & $8.68\cdot 10^{-3}$  & 1.7300 \\
140 & 1.5364 & $3.48\cdot 10^{-4}$  & 1.5034 \\
150 & 1.5039 & $6.39\cdot 10^{-5}$  & 1.4792 \\
160 & 1.4816 & $1.20\cdot 10^{-5}$  & 1.4616 \\
200 & 1.4352 & $2.84\cdot 10^{-8}$  & 1.4232 \\
300 & 1.4004 & $8.03\cdot 10^{-13}$ & 1.3931 \\
\hline
\end{tabular}
\end{table}
\newpage
For the bilayer platform, the physical layout was such that two 134 nm elliptical-hole unit-cells were separated by a 54 nm air gap and excited by plane waves spanning the wavelength range from 120 nm to 150 nm with a step of 1 nm. Both the COMSOL setup and RCWA simulations employed periodic boundary conditions to approximate the behavior of an infinite periodic metasurface; moreover, RCWA enables the parallelization of computations across multiple geometrical and spectral parameters, allowing all the aforementioned optical properties to be efficiently characterized. The presence of non-zero extinction coefficients in MgF$_2$ results in light absorption ($\mathrm{A} \approx$ 30 \% on average, compatible with $k \approx 0.018$), moreover the nominal pitch of the unit-cells is such that transmitted diffraction orders are present, although they retain less than $10\%$ of the transmitted power, leaving the zero-order efficiency of the unit-cells at about 58\% (Figure S1b in SI).  \\

Once the phase response of the meta-atoms was obtained, a MATLAB algorithm based on the angular spectrum method (ASM) was used to finalize the design of all metalenses \cite{Isnard:25}. The radial $ (r = \sqrt{x^2 + y^2})$ phase profile required to focus light at a distance $f_0$ without chromatic aberration suppression is\cite{Khorasaninejad2017}:

\begin{equation}\label{eq:lens}
\Phi(r) = -\frac{2\pi}{\lambda_0} \left(\sqrt{r^2 + f_0^2} - f_0 \right),
\end{equation}

where $\lambda_0$ is the operational wavelength.
This hyperbolic profile compensates for the optical path difference across the aperture but corresponds to an analytical continuous phase profile that needs to be discretized using the available LUTs, assigning to each grid-space the element whose response best approximates the local phase value.\\
To establish a quantitative criterion for significant comparisons, the metalenses focusing response was analyzed for a fixed $f$-number, $f/\# = f_0/D$, where $f_0$ is the nominal focal length and $D$ is the metalens diameter. In the paraxial approximation, the depth of focus (DOF) at a central wavelength $\lambda_0$ is given by $\text{DOF} = 4 \lambda_0 (f/\#)^2$.
For an uncompensated diffractive metalens, the intrinsic chromatic focal shift $\Delta f$ across an operational bandwidth $\Delta \lambda$ centered at $\lambda_0$ scales as $\Delta f \approx f_0 (\Delta \lambda / \lambda_0)$. As established in foundational studies on flat optics performance \cite{Presutti:20}, a metalens operates in a naturally achromatic regime as long as this chromatic focal shift remains within the depth of focus ($\Delta f \le \text{DOF}$). In terms of the $f$-number, this condition imposes the physical threshold:
\begin{equation}
f/\# \ge \frac{1}{2} \sqrt{\frac{f_0 \Delta \lambda}{\lambda_0^2}},
\label{eq:fnumber_limit}
\end{equation}
which can be also expressed in terms of Fresnel number $N_F = D^2 / (4 \lambda_0 f_0)$ as $N_F \le \lambda_0 / \Delta \lambda$. While this threshold is a known criterion, here we validate its applicability specifically in the FUV regime. In this framework, high $f$-number configurations (Regime I) naturally accommodate chromatic focal shifts within their extended DOF ($\Delta f \le \text{DOF}$), making explicit dispersion engineering redundant. Conversely, a tight DOF (Regime II) cause small wavelength variations to shift the focus beyond the DOF limits ($\Delta f > \text{DOF}$), strictly necessitating group-delay engineering to achieve a true achromatic response.\\
This work provides the analysis of uncorrected (chromatic) single-wavelength optimized metalenses operating at 121.6 nm, and broadband dispersion-compensated (achromatic) metalenses working across the FUV spectral band spanning $\lambda_{\min} = 120\,\mathrm{nm}$ to $\lambda_{\max} = 150\,\mathrm{nm}$ ($\lambda_0 = 135\,\mathrm{nm}$, sampled at discrete wavelengths $N_\lambda = 31$ with a step size of $\Delta\lambda = 1\,\mathrm{nm}$). Beyond acting as a baseline to benchmark the broadband performance of the achromatic design, the chromatic metalenses were explicitly evaluated for their inherent wavelength selectivity. Specifically, the focusing performance was investigated at the Lyman-$\alpha$ emission line ($\lambda = 121.6\,\mathrm{nm}$) and the spectral rejection at neighboring plasma emission lines was quantified.\\
For these metalenses, the radial phase profile required to focus incident radiation at a wavelength $\lambda$ to a nominal focal length $f$ is given by equation \ref{eq:lens}. Because the phase explicitly depends on $1/\lambda$, the effective focal length exhibits strong chromatic dispersion, $f(\lambda) = f_0\,\lambda_0/\lambda$, where $\lambda_0$ is the design wavelength at which the lens focuses at the nominal distance $f_0$.
To eliminate chromatic aberration over a broad spectral bandwidth, the phase profile must satisfy the Taylor series expansion with respect to the central angular frequency $\omega_c = 2\pi c / \lambda_0$ \cite{Chen2018_Broadband, Presutti:20, McClung2020_Atwill}:
\begin{equation}
\phi(r, \omega) = \phi(r, \omega_c) + \left. \frac{\partial \phi(r, \omega)}{\partial \omega} \right|_{\omega_c} (\omega - \omega_c)
\label{eq:taylor_phase}
\end{equation}
where the second term defines the required radial GD profile to be synthesized by the nanostructures. To guarantee strict adherence to the first-order Taylor expansion in Equation~\ref{eq:taylor_phase}, the spectral phase response of the meta-atoms must exhibit high linearity across the operational bandwidth. In the double-layer suspended membrane configuration \cite{zhou2018}, multi-reflections and Fabry--Pérot cavity resonances within the $54\text{ nm}$ air gap, alongside inter-layer near field coupling, can induce non-linear phase jumps. 
To isolate purely dispersive behavior, the phase profile of each double-layer unit-cell combination was evaluated using a vectorized linear regression model versus the relative angular frequency $\Delta\omega = \omega - \bar{\omega}$. The linearity of the phase evolution was quantitatively verified by calculating the coefficient of determination, $R^2$, between the simulated phase profile and the linear fit. A threshold mask ($R^2 \ge 0.97$) was applied to the raw LUT to discard non-linear resonant combinations while retaining only meta-atoms with ideal GD dynamics, high average transmittance, and predictable phase shifts at the central design wavelength $\lambda_0 = 135\text{ nm}$, which restricts the effective GD to a maximum of about 2 fs.
This method was tested for analytical chromatic and an achromatic designs, and then compared to the results obtained from the simulated achromatic metalenses, validating the passive approach for direct chromatic aberration compensation in FUV systems using ultra-compact transmissive platforms based on MgF$_2$.

\section{Results and discussion}
\label{sec:proj}

The first analysis concerns chromatic metalenses based on circular nano-holes operating at 121.6 nm of wavelength for fixed f-number, i.e. $f/\# = 15$, and different lens diameters; however, the GDs in this configuration are insufficient for broadband achromatic operation across the $120\text{ nm}$--$150\text{ nm}$ spectral window, as demonstrated by calculating the chromatic shifts in a 30 nm window around the nominal wavelength. Hence, the geometry is modified into elliptical nano-holes, adding the degrees of freedom required to achieve a successful compensation of chromatic aberration. \\

\begin{figure}[h!]
    \centering
    \includegraphics[width=1\linewidth]{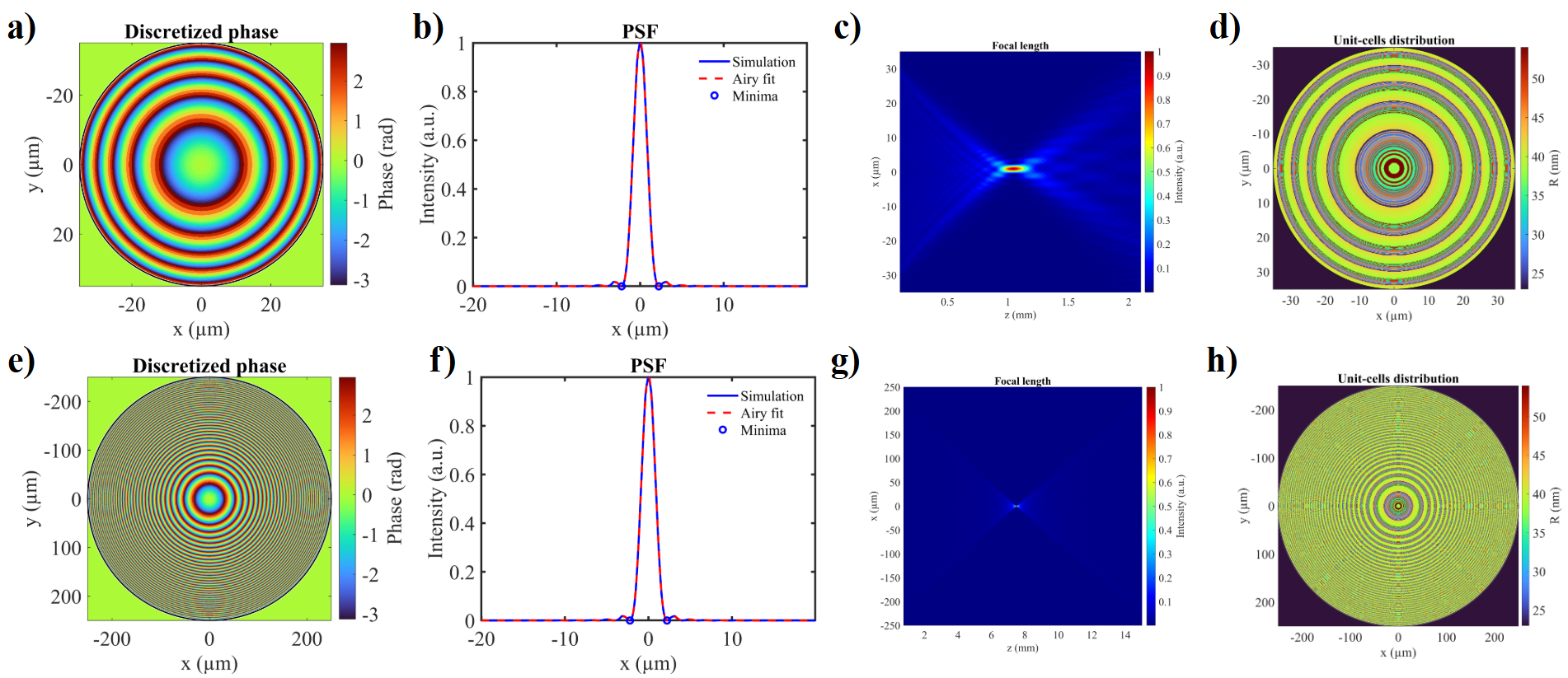}
    \caption{\small a)-d) discretized phases, PSF, focal length and physical layout of the circular holes metalens optimized for operation at 121.6 nm of wavelength, D = 70 $\mu$m (ML1); e)-h) same simulation results for the D = 500 $\mu$m metalens (ML2).}
    \label{fig:phases}
\end{figure}

The simulation results for the 70~$\mu$m diameter metalens (ML1) are presented in Figure~\ref{fig:phases}a--d, while for the 500~$\mu$m metalens (ML2) are in Figure~\ref{fig:phases}e--h. The optical system parameters and focusing performance are summarized in Table~\ref{tab:results_booktabs}. Additional results on the optical performance of the MgF$_2$ platform obtained by COMSOL simulations are detailed in Supporting Information Figure~S1. Both designs closely match diffraction-limited expectations: simulated Airy disk diameters ($4.47\,\mu\text{m}$ and $4.5\,\mu\text{m}$ for ML1 and ML2, respectively) align with theoretical predictions ($d_{\text{Airy}} = 2.44 \lambda_0 (f/\#) = 4.45\,\mu\text{m}$ at $\lambda_0 = 121.6\,\text{nm}$). 
Furthermore, the focusing efficiency within the Airy disk assumes values above $50\%$.
To evaluate the necessity and impact of dispersion compensation across the operational bandwidth ($\Delta\lambda = 30\,\text{nm}$, spanning $120\,\text{nm}$ to $150\,\text{nm}$), the chromatic response of both architectures was analyzed with respect to the theoretical DOF (Table \ref{tab:results_booktabs}).

\newpage

\begin{table}[h!]
\centering
\caption{\small Optical system parameters, nominal and simulated, evaluated at the design wavelength of $\lambda_0 = 121.6 \text{ nm}$ for ML1 and ML2.}
\label{tab:results_booktabs}
\renewcommand{\arraystretch}{1.2}
\begin{tabular}{l c c l}
\toprule
\textbf{Parameter} & \textbf{ML1} & \textbf{ML2} & \textbf{Note} \\
\midrule
$D$ & 70 $\mu$m  & 500 $\mu$m & Diameter\\
$f_0$ & 1.05 mm & 7.5 mm & Nominal focal length \\
NA & 0.033 & 0.033 & Numerical aperture  \\
$N_F$ & 9.6 & 68.5 & Fresnel number  \\
DOF & 109.4 $\mu$m &  109.4 $\mu$m & Depth of focus\\
$\Delta f$ & 259 $\mu$m & 1.85 mm & Chromatic focal shift \\
$\Delta \lambda_{max}$ & 12.7 nm & 1.8 nm & Maximum intrinsic bandwidth\\
$d^{th}_{\text{Airy}}$ & 4.45 $\mu$m & 4.45 $\mu$m & Airy disk diameter, th. \\
$d^{sim}_{\text{Airy}}$ & 4.47 $\mu$m & 4.5 $\mu$m & Airy disk diameter, sim. \\
$\eta_{\text{Airy}}$ & 53.2\% & 53\% & Airy disk efficiency \\
\bottomrule
\end{tabular}
\end{table}

ML1 ($f_0 = 1.05\,\text{mm}$) exhibits an intrinsic chromatic focal shift of $\Delta f \approx 259.05\,\mu\text{m}$ ($\approx 2.4 \text{DOF}$), corresponding to an uncompensated achromatic bandwidth limit of $\Delta \lambda_{\text{max}} \approx 12.67\,\text{nm}$. This places ML1 in a shallow Regime~II, where the DOF is not sufficient to naturally accommodate great chromatic shifts. The larger aperture of ML2 ($f_0 = 7.50\,\text{mm}$) results in an even stronger focal shift, namely $\Delta f \approx 1.85\,\text{mm}$ ($\approx 16.9\text{DOF}$), together with a narrow intrinsic bandwidth of $\Delta \lambda_{\text{max}} \approx 1.77\,\text{nm}$. Consequently, ML2 operates strictly in Regime~II ($\Delta f \gg \text{DOF}$). Owing to its strong dispersion, however, ML2 could be applied as a self-filtering narrowband optical element, exhibiting a sharp spectral response with a narrow bandpass of $\Delta\lambda_{\text{FWHM}} \approx 1.6\text{ nm}$. 
In contrast, ML1 displays a wider FWHM bandpass of $\Delta\lambda_{\text{FWHM}} \approx 11.2\,\text{nm}$, reflecting weaker intrinsic spectral rejection, e.g. across neighboring emission lines.

\newpage
To operate in the achromatic configuration and compensate the aberration over a $30\text{ nm}$ bandwidth from $\lambda = 120\text{ nm}$ to $\lambda = 150\text{ nm}$, meta-atoms must simultaneously satisfy the required spatial phase profile and the target radial GD (Equation~\ref{eq:taylor_phase}). For very high $f$-number systems, elliptical hole single-layer metalenses offer sufficient GD coverage (Figure~\ref{fig:luts}c and Supporting Information Figure~S2), i.e., GD = 0.53 fs for f/60 metalenses.
 However, tighter focusing requirements demand higher group delays that exceed single-layer capabilities: for example, the required GD for f/15 metalenses reaches about 2 fs. To approximate such values, it is possible to exploit the double-layer suspended membrane architecture (Figure~\ref{fig:luts}d). As shown in Figure~\ref{fig:luts}e, coupling between the two nanostructured layers extends the achievable GD range significantly while maintaining a relatively high average transmittance. Spatial distributions of the structural parameters across the metasurface quadrant for $f/15$ and $f/30$ bi-layer configurations are provided in Supporting Information Figures~S3 and S4, respectively.

\begin{figure}[h!]
    \centering
    \includegraphics[width=1\linewidth]{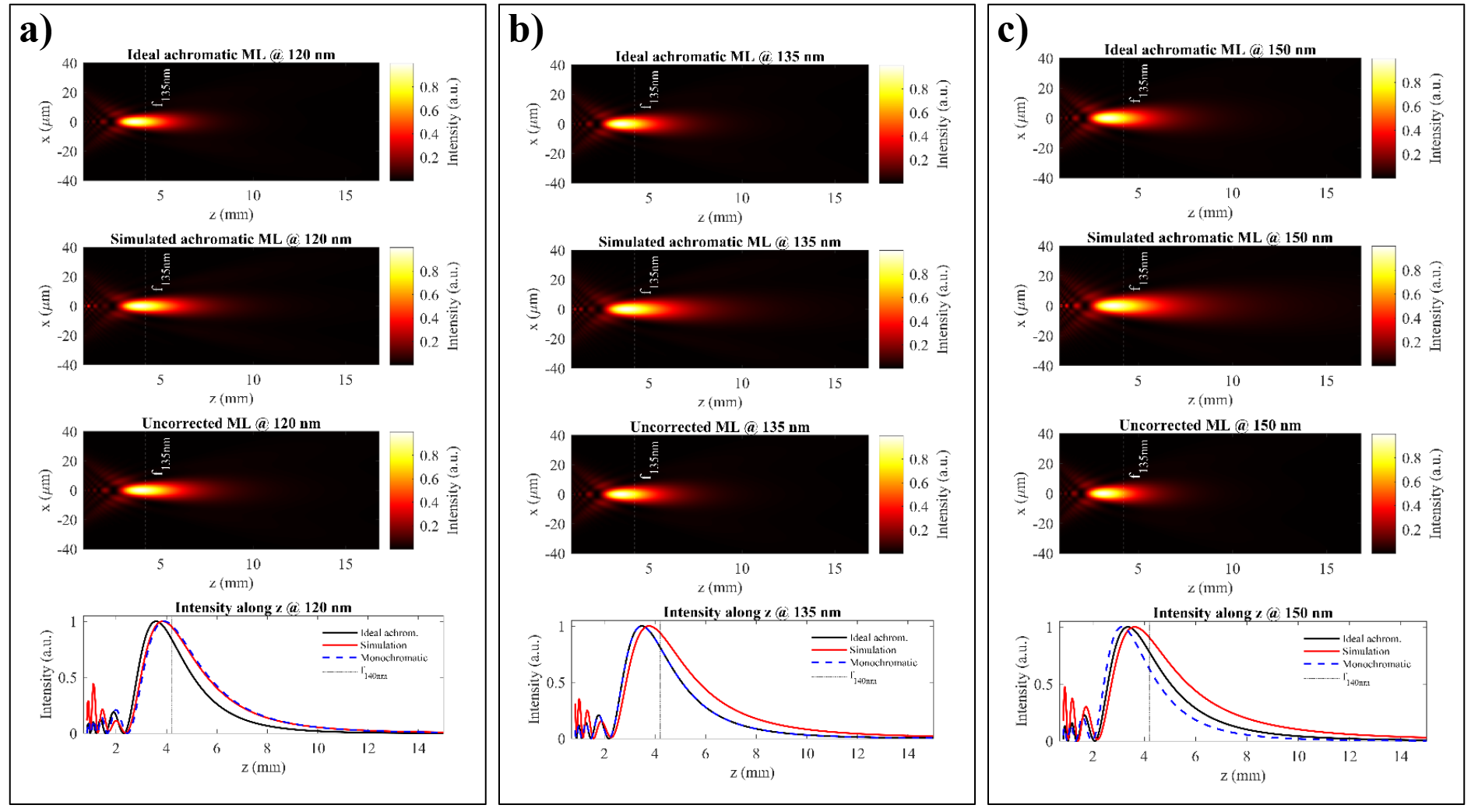}
    \caption{\small results for the f/60 single layer metalens: a) comparison between an ideal achromatic, the simulated achromatic design, and a chromatic metalens at 120 nm of wavelength; b) and c) same results retrieved at 135 nm and 150nm of wavelength, respectively.}
    \label{fig:int_achrom_f60}
\end{figure}

\begin{figure}[h!]
    \centering
    \includegraphics[width=1\linewidth]{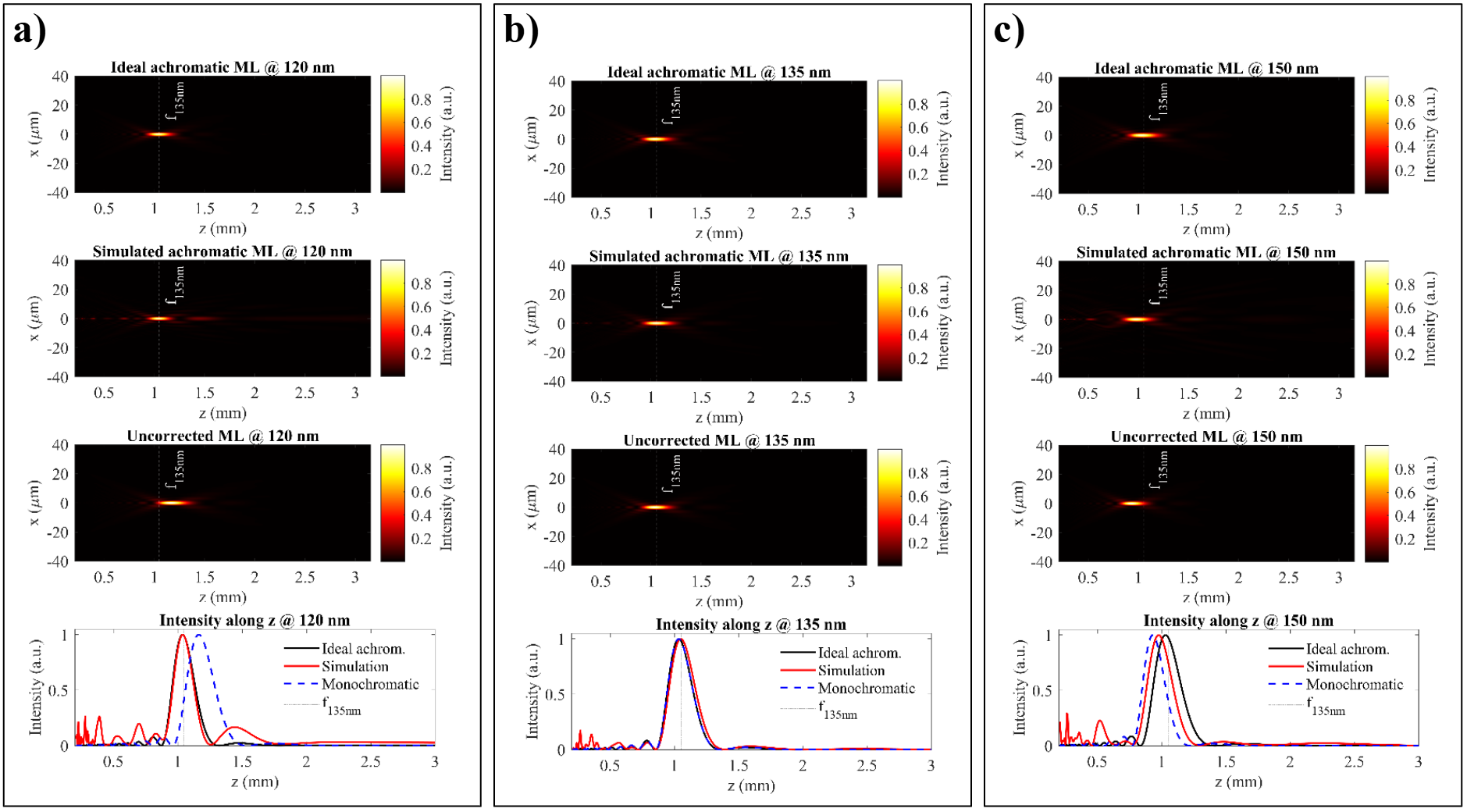}
    \caption{\small Results for the f/15 bilayer metalens simulation: a) comparison between an ideal achromatic, the simulated achromatic design, and a chromatic metalens at 120 nm of wavelength; b) and c) same results retrieved at 135 nm and 150nm of wavelength, respectively.}
    \label{fig:int_achrom_f15}
\end{figure}

\begin{figure}[h!]
    \centering
    \includegraphics[width=1\linewidth]{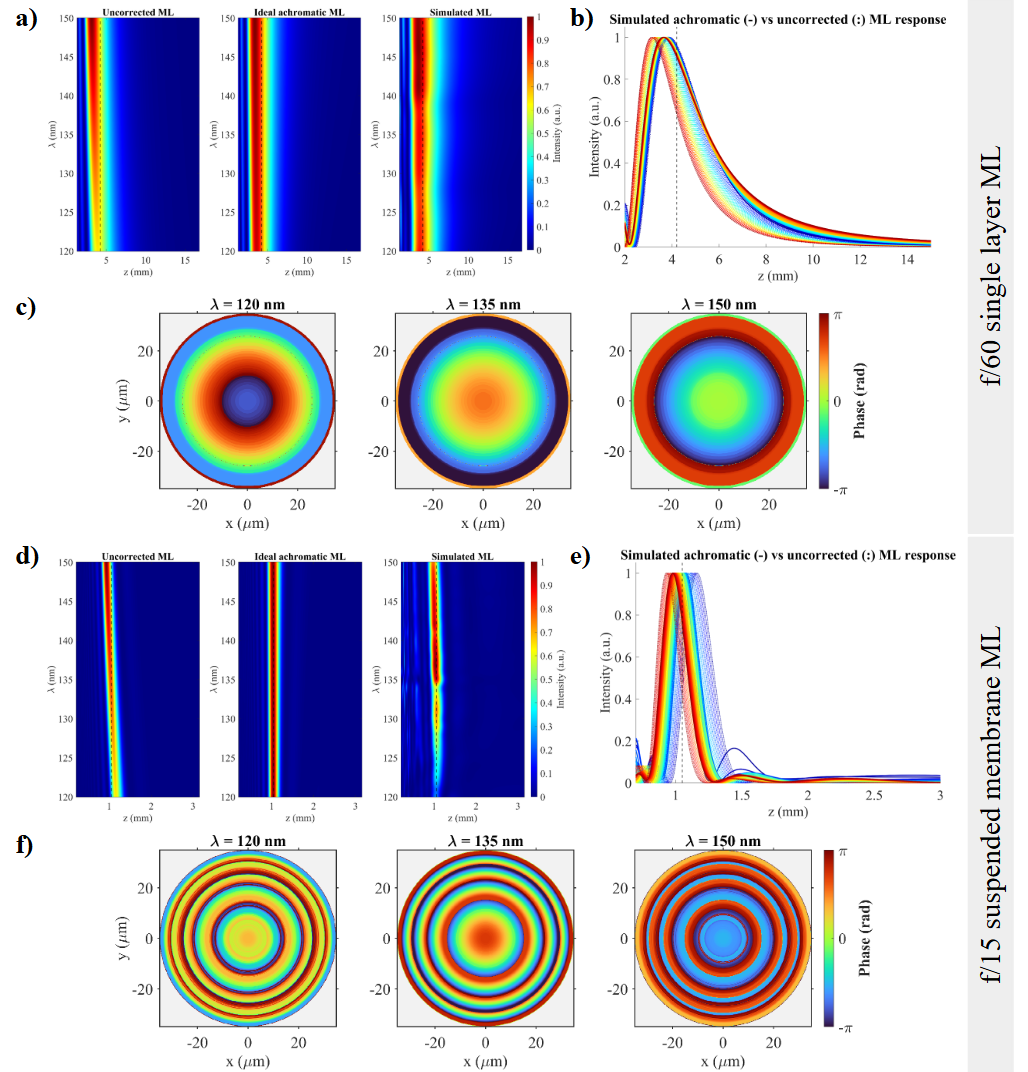}
    \caption{\small a) and d) comparison between the focus positions for a monochromatic, an ideal achromatic, and the simulated achromatic f/60 and f/15 metalenses; b) and e) comparison between a monochromatic and the simulated achromatic f/60 and f/15 metalenses normalized axial intensities; c) and f) phase evolution of the simulated f/60 and f/15 metalenses at 120, 135 and 150 nm, respectively.}
    \label{fig:cfr_layers}
\end{figure}

The focusing performance of the designed broadband achromatic metalenses was evaluated across three representative configurations: $f/15$, $f/30$, and $f/60$. Table~\ref{tab:wave_optics_parameters} outlines the nominal optical parameters at the central wavelength $\lambda_0 = 135\text{ nm}$. 
The simulated Airy disk diameters confirm diffraction-limited performance in all cases, achieving focusing efficiencies of $47.7\%$ ($f/15$), $51.9\%$ ($f/30$), and $53.1\%$ ($f/60$), close to the chromatic metalenses efficiencies.
Figures~\ref{fig:int_achrom_f60} and \ref{fig:int_achrom_f15} compare the focal spot profiles of chromatic, simulated achromatic, and ideal achromatic metalenses at $\lambda = 120\text{ nm}$, $135\text{ nm}$, and $150\text{ nm}$ for the $f/60$ and $f/15$ designs, respectively. Corresponding results for the $f/30$ configuration are depicted in Supporting Information Figure~S5. While the monochromatic focus shifts along the optical axis, the simulated achromatic metalenses maintain a stable focus at the nominal focal plane across the entire spectral band, confirming the correct functioning of the proposed devices.
A detailed quantitative comparison of focal stability, axial intensity, and phase evolution is shown in Figure~\ref{fig:cfr_layers} (with $f/30$ axial plots available in Supporting Information Figure~S6). Figure~\ref{fig:cfr_layers}a,d demonstrates how monochromatic focal points drift, whereas the simulated achromatic focal planes remain locked close to the ideal achromatic baseline.\\

\begin{figure}[h!]
    \centering
    \includegraphics[width=1\linewidth]{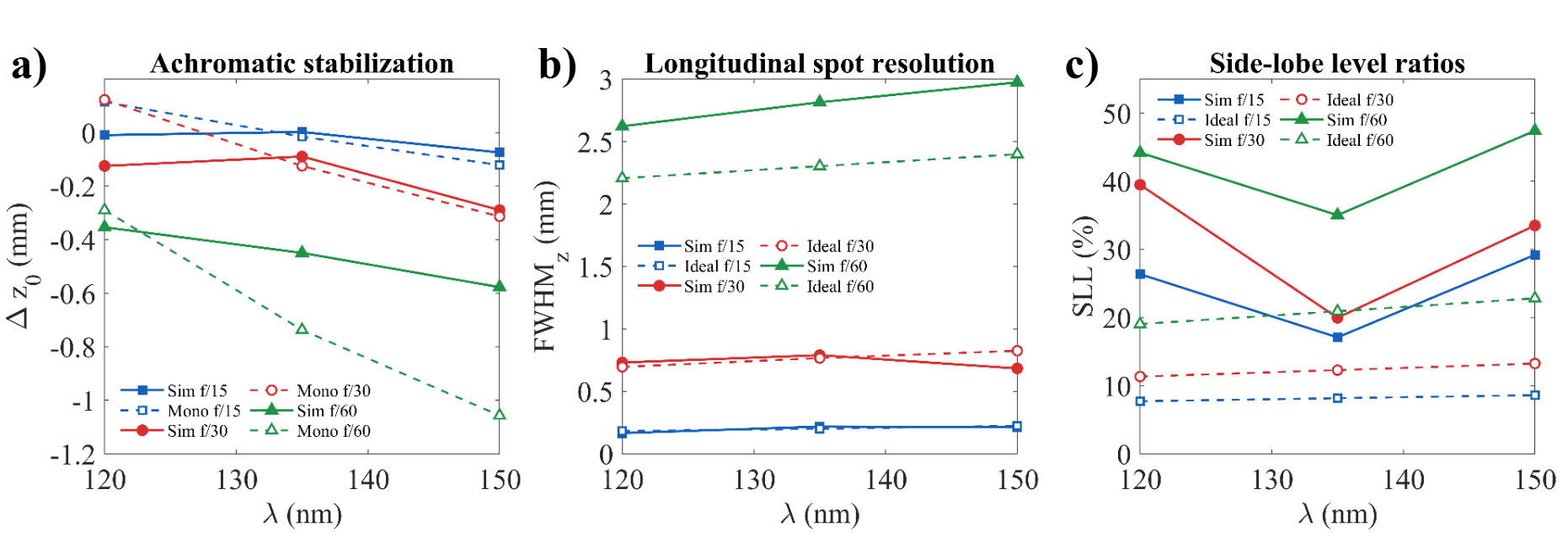}
    \caption{\small Axial focal performance and chromatic response of the metalenses. a) achromatic focal stabilization ($\Delta z_0$) compared to the monochromatic reference with respect to the nominal focal length. b) axial spot resolution ($\text{FWHM}_z$) for simulated metalenses alongside ideal diffraction-limited analytical model. c) side-lobe level ($\text{SLL}$) ratios across the wavelength band. Data correspond to $f/15$ (blue), $f/30$ (red), and $f/60$ (green) configurations. }
    \label{fig:cfr_results}
\end{figure}

To further evaluate the broadband focusing capability of the proposed metaoptics, a comprehensive quantitative performance assessment across the $30\text{ nm}$ FUV window was conducted, as detailed in Supporting Information Table~S1 and Figure~\ref{fig:cfr_results}. The focal position stability (Figure~\ref{fig:cfr_results}a) represents a key figure of merit for achromatic performance: for the $f/15$ configuration ($f_0 = 1.05\text{ mm}$), a wavelength-selective metalens exhibits severe dispersion, shifting its focal distance by $+0.114\text{ mm}$ at $\lambda = 120\text{ nm}$ and $-0.121\text{ mm}$ at $\lambda = 150\text{ nm}$, yielding a total focal drift of $\Delta z_{\text{drift}} \approx 0.236\text{ mm}$. 

\newpage

\newpage
\begin{table}[h!]
\centering
\caption{\small Optical system parameters, diffraction-limited Airy disk diameters, and focusing efficiency within the Airy disk evaluated at the central design wavelength $\lambda_0 = 135\text{ nm}$.}
\label{tab:wave_optics_parameters}
\renewcommand{\arraystretch}{1.2}
\begin{tabular}{l c c c l}
\toprule
\textbf{Parameter} & \textbf{$f/15$} & \textbf{$f/30$} & \textbf{$f/60$} & \textbf{Note} \\
\midrule
$D$ & 70 $\mu$m & 70 $\mu$m & 70 $\mu$m & Diameter \\
$f_0$ & 1.05 mm & 2.10 mm & 4.20 mm & Focal length\\
$NA$ & 0.033 & 0.017 & 0.008 & Numerical aperture\\
$N_F$ & 8.6 & 4.3 & 2.2 & Fresnel number\\
$d^{th}_{\text{Airy}}$ & 4.94 $\mu$m & 9.88 $\mu$m & 19.76 $\mu$m & Airy disk diameter, th. \\
$d^{sim}_{\text{Airy}}$ & 4.96 $\mu$m & 9.94 $\mu$m & 19.79 $\mu$m & Airy disk diameter, sim.\\
$\eta_{\text{Airy}}$ & 47.7\% & 51.9\% & 53.1\%  & Airy disk efficiency\\
\bottomrule
\end{tabular}
\end{table}

In contrast, the simulated bi-layer achromatic metalens suppresses this effect by over $67\%$, restricting deviations to $-0.009\text{ mm}$ at $120\text{ nm}$ and $-0.074\text{ mm}$ at $150\text{ nm}$ ($\Delta z_{\text{drift}} \approx 0.077\text{ mm}$).
The theoretical DOF yields $0.1215\text{ mm}$, $0.486\text{ mm}$, and $1.944\text{ mm}$ for $f/15$, $f/30$, and $f/60$ at $\lambda_0 = 135\text{ nm}$, respectively. For a $D = 70\,\mu\text{m}$ aperture over $\Delta\lambda = 30\text{ nm}$, Equation~\ref{eq:fnumber_limit} sets a physical threshold of $f/\# \approx 28.8$ dividing the two operational regimes. At $f/15 < 28.8$ (Regime~II), the uncompensated chromatic focal drift exceeds the DOF ($\Delta z_{\text{drift}} \approx 1.94\text{DOF}$); here, active group-delay engineering is essential, successfully pulling the simulated achromatic focal planes together ($\Delta z_{\text{drift}} \approx 0.63\text{DOF}$). \\
As the $f$-number increases to $f/30$ and $f/60$, the quadratic expansion of the DOF relaxes the chromatic constraint. For $f/30$, which sits near the theoretical threshold, the uncompensated focal drift ($\Delta z_{\text{drift}} \approx 0.436\text{ mm}$) naturally drops below the depth of focus ($\Delta z_{\text{drift}} \approx 0.90\text{DOF}$), marking the transition into Regime~I, while the achromatic metalens restricts the residual drift to $0.200\text{ mm}$ ($0.41\text{DOF}$). At $f/60$, the extended Rayleigh range easily accommodates the uncompensated dispersion ($\Delta z_{\text{drift}} \approx 0.40\text{DOF}$), causing the simulated achromatic metalens and the ideal achromatic reference to converge identically ($\Delta z_{\text{drift}} = 0.224\text{ mm}$, $0.12\text{DOF}$) and confirming that high $f$-number architectures inherently suffer from less chromatic aberration.\\

In addition to focal tracking, spatial spot quality and energy concentration exhibit clear trade-offs across the three configurations. The axial spot resolution, quantified via the full-width at half-maximum (Figure~\ref{fig:cfr_results}b), closely traces the theoretical model for all wavelengths, systematically increasing from $0.165\text{--}0.218\text{ mm}$ for $f/15$, to $0.683\text{--}0.790\text{ mm}$ for $f/30$, and reaching $2.623\text{--}2.975\text{ mm}$ for $f/60$, while the corresponding transverse PSFs (Figure~S7 of SI) exhibit tight symmetric maxima that follow the analytical model.
Furthermore, spatial background noise and higher-order diffraction features remain well controlled across the operational spectrum. The side-lobe level (SLL), defined as the ratio of the first secondary peak intensity to the central focal maximum ($I_{\text{side}}/I_{\max}$), reaches its minimum at the central design wavelength $\lambda_0 = 135\text{ nm}$ ($17.1\%$ for $f/15$, $20.0\%$ for $f/30$, and $35.0\%$ for $f/60$) and increases moderately toward the band edges up to $29.2\%$, $39.5\%$, and $47.4\%$, respectively (Figure~\ref{fig:cfr_results}c and Table~S1 in SI). As expected, the simulated SLL values remain higher than the ideal analytical benchmark ($7.7\text{--}22.8\%$), directly reflecting the physical impact of spatial phase discretization, local transmittance variations, and higher-order phase dispersion away from $\lambda_0$. 

\newpage From a system-level perspective, restricting secondary lobe intensity relative to the central focal peak prevents energy leakage into the background, thereby maximizing spatial contrast and signal-to-noise ratio (SNR).
The practical viability of the bi-layer suspended membrane relies on its structural stability. As analyzed in SI, Section 2, the baseline analytical estimates for a thin membrane ($D_R \approx 1.4 \times 10^{-11}\text{ N}\cdot\text{m}$) yield a gravitational sag of $w_{\text{grav}} \approx 19\text{ pm}$, which is much smaller than the cavity gap of $54\text{ nm}$. 
\newpage 
Although perforation (hole area fractions up to $64\%$) and nanoscale electrodynamic interactions (Casimir/van der Waals forces) will lower the effective flexural rigidity, intrinsic residual tensile stress ($\sigma_0 \approx 100\text{ MPa}$) is expected to maintain structural integrity and prevent pull-in collapse. However, for future studies to further develop this platform, dedicated multi-physics modeling of the fully perforated membrane will be required, particularly to optimize fabrication protocols and experimental performance characterizations.

\section{Conclusions}

This work establishes an efficient platform for chromatic and broadband achromatic metaoptics operating in the FUV regime down to $\lambda = 120\,\text{nm}$. By developing a physics-driven framework, it has been possible to find a threshold condition for $f/\#$ that formally delineates uncompensated operation from dispersion-engineered achromatic focusing. This provides additional insights on group-delay engineering requirements for short-wavelength meta-optics.
Demonstrated by implementing suspended bi-layer $\mathrm{MgF}_2$ membrane architectures across $f/15$ and $f/30$ configurations, our design achieves excellent dispersion compensation over a $30\,\text{nm}$ FUV operational window. In the $f/15$ regime, group-delay engineering suppresses chromatic focal drift by over $67\%$, successfully locking the focal plane well within the DOF. The platform maintains high focal purity with focusing efficiencies exceeding $45\%$ and diffraction-limited spot sizes.
Simultaneously, for applications requiring high spectral purity, uncompensated chromatic metalenses exploit strong focal dispersion to function as self-filtering, narrow-band optical elements. At the Lyman-$\alpha$ emission line ($\lambda_0 = 121.6\,\text{nm}$), larger-aperture chromatic designs exhibit a narrow acceptance bandwidth ($\Delta\lambda_{\text{max}} \approx 1.8\,\text{nm}$), providing over $96\%$ out-of-band power rejection against neighboring plasma and solar emission lines (such as N~V at $123.88\,\text{nm}$ and C~III at $117.57\,\text{nm}$). 
By bridging the gap between group-delay dispersion engineering and FUV material constraints, this suspended $\mathrm{MgF}_2$ membrane technology offers a transformative metaoptics alternative to bulkier standard systems.

\section*{Acknowledgements}
G.E.L. thanks the CINECA projects DENZMODE (ID:HP10CILT35)  under the ISCRA initiative, for the availability of high-performance computing resources and support. This work has been supported by the “Dipartimento di Eccellenza” program (2023-2027) at the Department of Physics of the University of Pisa (CUP I57G22000720004).

\section*{Data availability}
The RCWA metalens design code and look-up tables are openly available on Zenodo (DOI: 10.5281/zenodo.25058024)

\printbibliography

\end{document}


\maketitle
\renewcommand{\thefigure}{S\arabic{figure}}

\setcounter{table}{0}
\renewcommand{\thetable}{S\arabic{table}}
\begin{abstract}

Optical metasurfaces enable arbitrary wavefront shaping through subwavelength resonators and offer ultra-thin alternatives to conventional refractive optics. Extending their operation into the Far-Ultraviolet (FUV) regime, however, remains severely constrained by tight nanofabrication tolerances and intrinsic material absorption. In this work, we numerically demonstrate the potential of nanostructured $\mathrm{MgF}_2$ layers and membranes deposited on $\mathrm{MgF}_2$ bulk to design FUV chromatic and broadband achromatic metalenses. Operating in a range of wavelengths  from $120~\mathrm{nm}$ to $150~\mathrm{nm}$ with high structural stability, this architecture effectively mitigates both chromatic dispersion and the high losses usually encountered at such short wavelengths with bulky transmissive optics, enabling cutting-edge operation in the FUV. 
\end{abstract}
\newpage
\section{Additional design information} 
\subsection{Chromatic metalenses}
\begin{figure}[h!]
    \centering
    \includegraphics[width=1\linewidth]{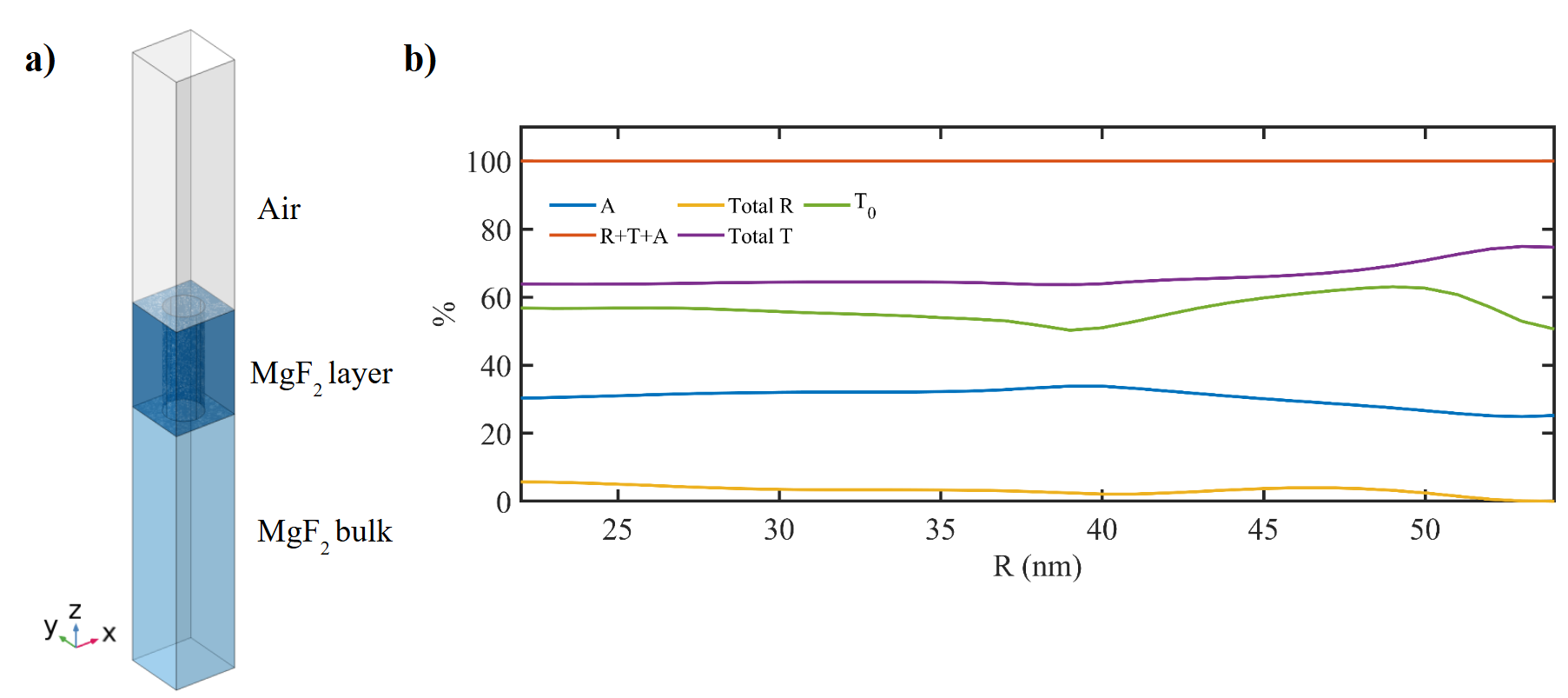}
    \caption{\small a) COMSOL unit-cell simulation layout, R = 35 nm hole; b) optical performance of the MgF$_2$ platform.}
    \label{fig:S18}
\end{figure}

\subsection{Single layer achromatic metalens}
\begin{figure}[h!]
    \centering
    \includegraphics[width=1\linewidth]{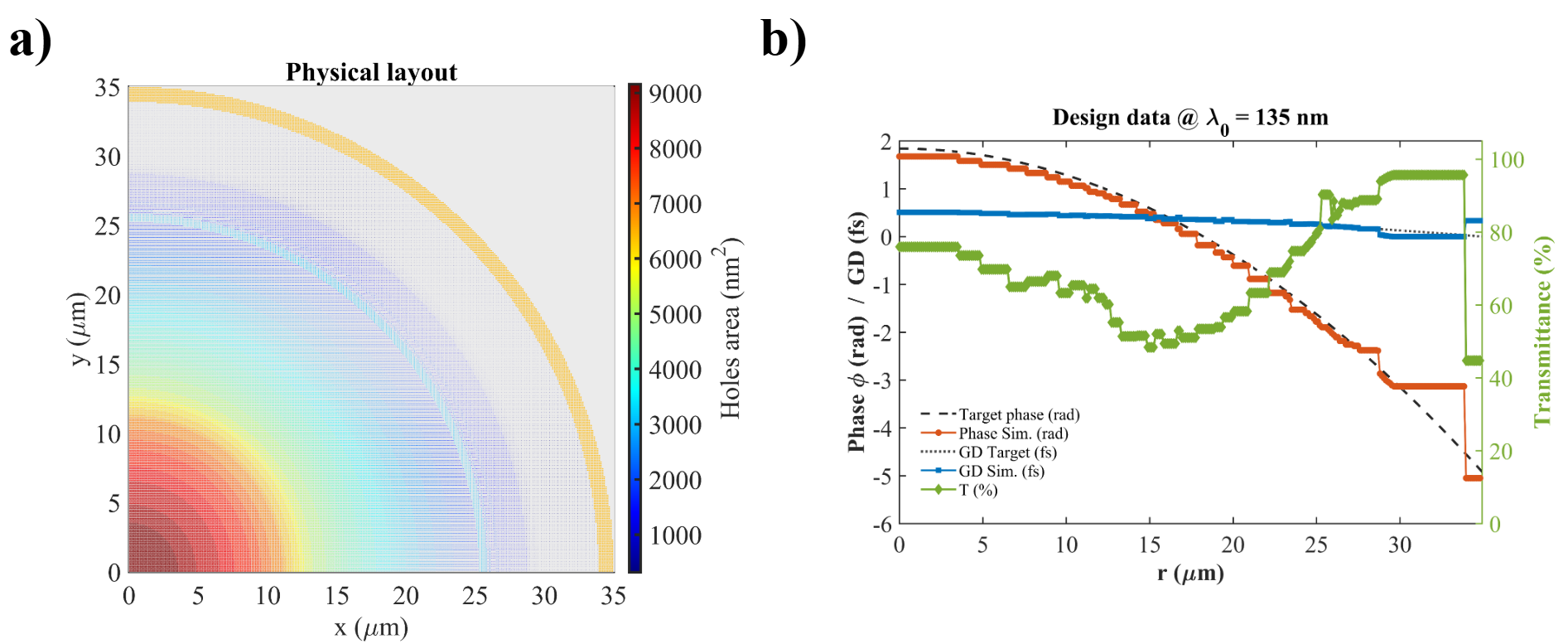}
    \caption{\small a) elliptical holes areas distribution across one quadrant of metasurfaces; b) target and simulated phase (orange), target and simulated group delay (blue) and average transmittance  (green). Minor phase deviations in the simulated phase profile at outer radii ($r > 29\,\mu\mathrm{m}$) stem from LUT discretization constraints, prioritizing GD linearity and high transmittance without affecting overall focusing performance.}
    \label{fig:S1}
\end{figure}

\newpage
\subsection{Double layer f/15 achromatic metalens} 

\begin{figure}[h!]
    \centering
    \includegraphics[width=0.73\linewidth]{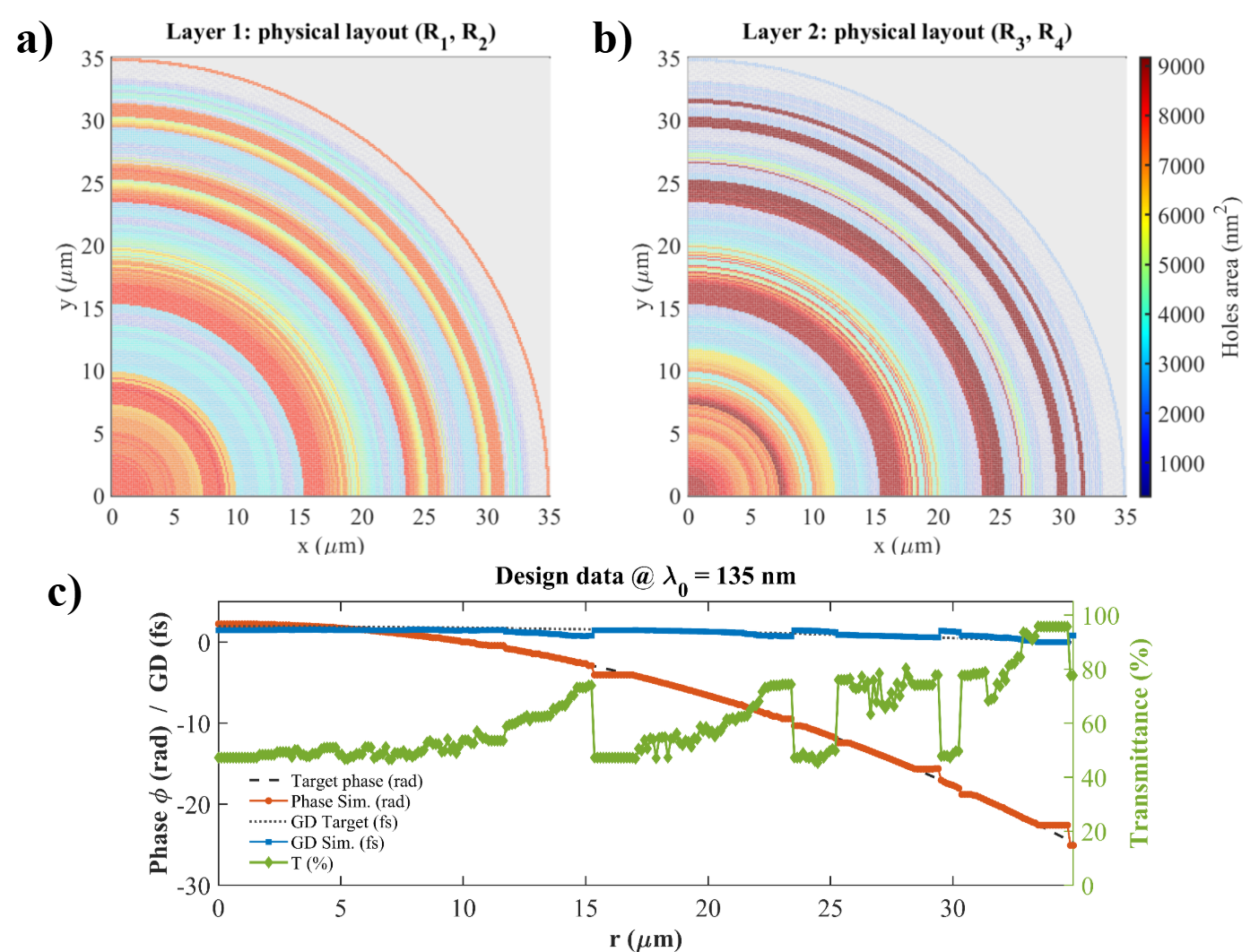}
    \caption{\small a) and b) elliptical holes distribution across one quadrant of metasurfaces at each layer; c) target and simulated phase (orange), target and simulated group delay (blue) and average transmittance  (green).}
    \label{fig:S5}
\end{figure} 

\subsection{Double layer f/30 achromatic metalens} 

\begin{figure}[h!]
    \centering
    \includegraphics[width=0.73\linewidth]{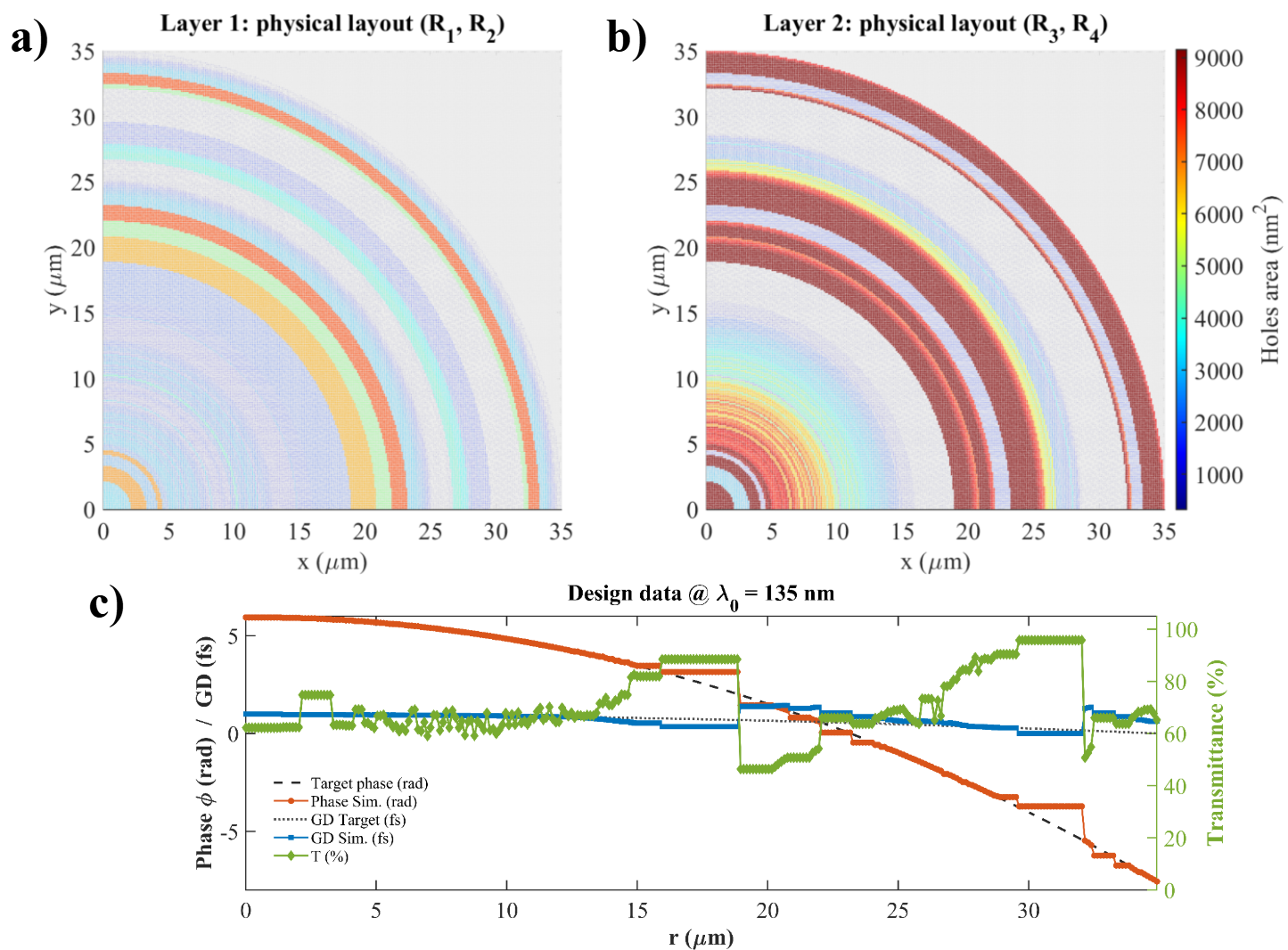}
    \caption{\small a) and b) elliptical holes area distribution across one quadrant for each layer; c) target and simulated phase (orange), group delay (blue), and transmittance (green). Minor phase deviations at $r > 29\,\mu\mathrm{m}$ stem from LUT discretization trade-offs prioritizing GD linearity and transmittance without affecting focusing performance.}
    \label{fig:S2}
\end{figure}

\begin{figure}[h!]
    \centering
    \includegraphics[width=0.9\linewidth]{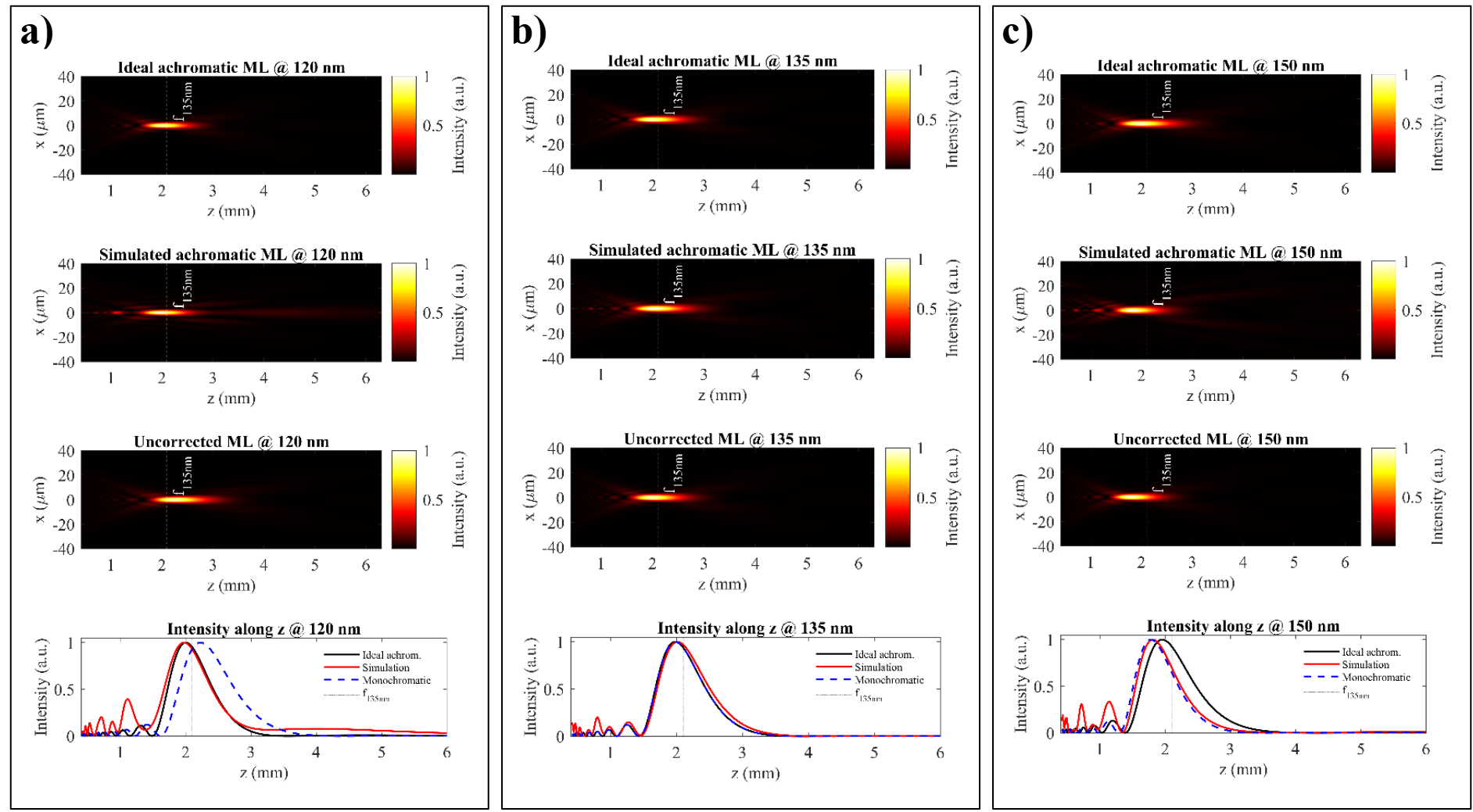}
    \caption{\small Results for the f/30 bilayer metalens simulation: a) comparison between a monochromatic, the simulated achromatic design, and an ideal achromatic metalens at 120 nm of wavelength; b) and c) same results retrieved at 135 nm and 150nm of wavelength, respectively.}
    \label{fig:S3}
\end{figure}

\begin{figure}[h!]
    \centering
    \includegraphics[width=0.7\linewidth]{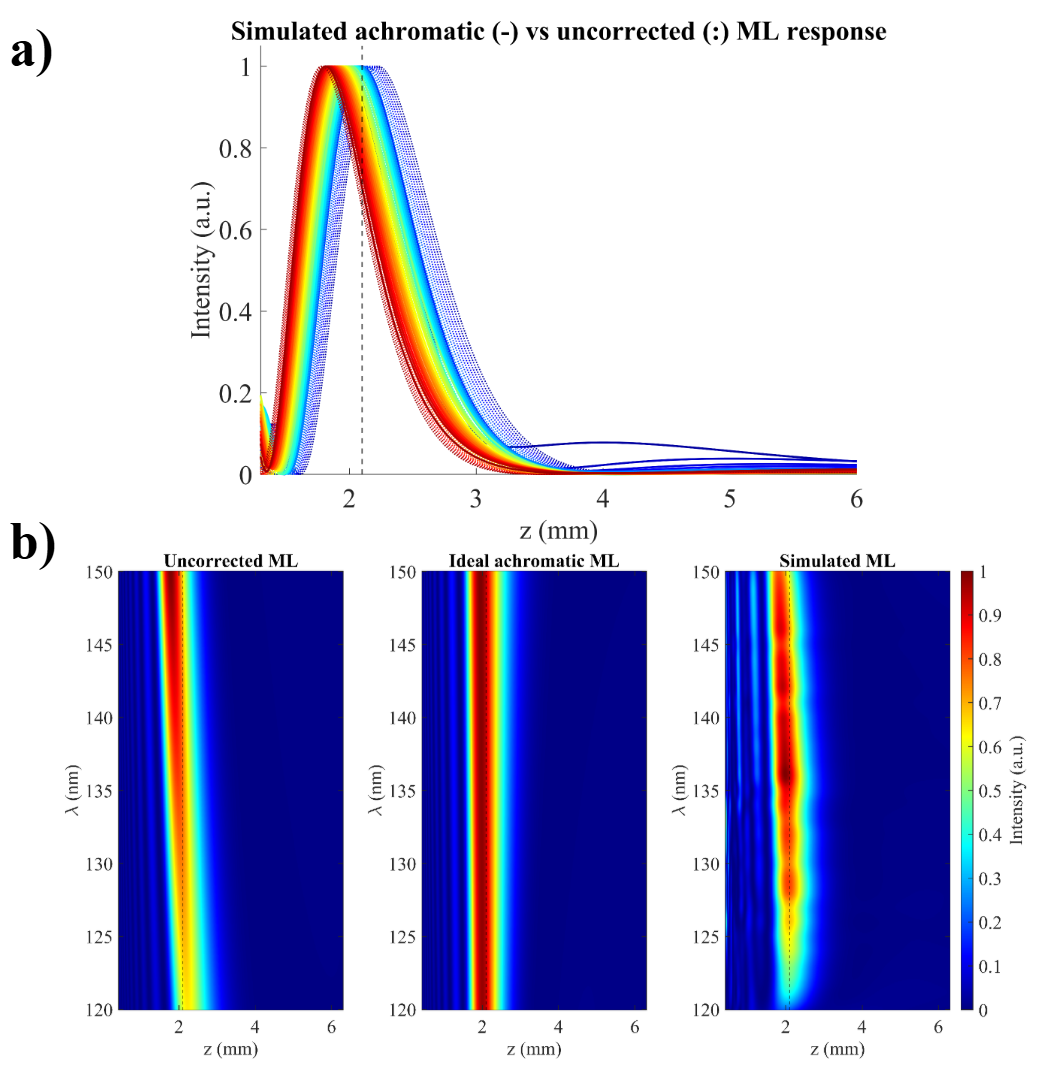}
    \caption{\small a) comparison between the focus positions for a monochromatic, an ideal achromatic, and the simulated achromatic f/30 metalens; b) comparison between a monochromatic and the simulated achromatic f/30 metalenses normalized axial intensities across the 30 nm band.}
    \label{fig:S4}
\end{figure}

\newpage
\subsection{Results comparison}
\begin{table}[h!]
\centering
\caption{\small Comparative performance metrics of simulated broadband achromatic metalens, ideal achromatic, and chromatic (wavelength selective) responses. Focal shifts ($\Delta z_0$) are evaluated relative to the theoretical nominal focal length, $f_0$ with normalized intensity across all cases. Notably, neither the chromatic nor the ideal achromatic designs focus precisely at the geometrical nominal focal length $f_0$ at the central wavelength $\lambda_0 = 135\text{ nm}$. This displacement of the axial intensity maximum toward the aperture is a direct manifestation of the Li--Wolf focal shift phenomenon \cite{Li81}.}
\label{tab:metalens_performance}
\small
\begin{tabular}{clcccc}
\toprule
\textbf{$\lambda$ (nm)} & \textbf{Design} & \textbf{$z_{\text{f}}$ (mm)} & \textbf{$\Delta z_0$ (mm)} & \textbf{FWHM (mm)} & \textbf{SLL (\%)} \\
\midrule
\multicolumn{6}{c}{\textbf{Configuration: $f/15$ \quad ($f_0 = 1.05\text{ mm}$)}} \\
\midrule
\multirow{3}{*}{120} 
 & Chromatic     & 1.165 & $+0.114$ & 0.230 & 8.1 \\
 & Simulation     & 1.041 & $-0.009$ & 0.165 & 26.4 \\
 & Ideal achromatic & 1.035 & $-0.015$ & 0.183 & 7.7 \\
\addlinespace
\multirow{3}{*}{135} 
 & Chromatic     & 1.035 & $-0.015$ & 0.200 & 8.2 \\
 & Simulation     & 1.053 & $+0.003$ & 0.218 & 17.1 \\
 & Ideal achromatic & 1.035 & $-0.015$ & 0.200 & 8.2 \\
\addlinespace
\multirow{3}{*}{150} 
 & Chromatic     & 0.929 & $-0.121$ & 0.183 & 8.1 \\
 & Simulation     & 0.976 & $-0.074$ & 0.212 & 29.2 \\
 & Ideal achromatic & 1.029 & $-0.021$ & 0.224 & 8.6 \\
\midrule
\multicolumn{6}{c}{\textbf{Configuration: $f/30$ \quad ($f_0 = 2.10\text{ mm}$)}} \\
\midrule
\multirow{3}{*}{120} 
 & Chromatic     & 2.223 & $+0.123$ & 0.860 & 12.3 \\
 & Simulation     & 1.975 & $-0.125$ & 0.731 & 39.5 \\
 & Ideal achromatic & 1.999 & $-0.101$ & 0.695 & 11.3 \\
\addlinespace
\multirow{3}{*}{135} 
 & Chromatic     & 1.975 & $-0.125$ & 0.766 & 12.3 \\
 & Simulation     & 2.011 & $-0.089$ & 0.790 & 20.0 \\
 & Ideal achromatic & 1.975 & $-0.125$ & 0.766 & 12.3 \\
\addlinespace
\multirow{3}{*}{150} 
 & Chromatic     & 1.787 & $-0.313$ & 0.683 & 12.3 \\
 & Simulation     & 1.811 & $-0.290$ & 0.683 & 33.5 \\
 & Ideal achromatic & 1.952 & $-0.148$ & 0.825 & 13.2 \\
\midrule
\multicolumn{6}{c}{\textbf{Configuration: $f/60$ \quad ($f_0 = 4.20\text{ mm}$)}} \\
\midrule
\multirow{3}{*}{120} 
 & Chromatic     & 3.911 & $-0.290$ & 2.623 & 20.9 \\
 & Simulation     & 3.847 & $-0.354$ & 2.623 & 44.2 \\
 & Ideal achromatic & 3.591 & $-0.609$ & 2.207 & 19.0 \\
\addlinespace
\multirow{3}{*}{135} 
 & Chromatic     & 3.463 & $-0.737$ & 2.303 & 20.9 \\
 & Simulation     & 3.751 & $-0.449$ & 2.815 & 35.0 \\
 & Ideal achromatic & 3.463 & $-0.737$ & 2.303 & 20.9 \\
\addlinespace
\multirow{3}{*}{150} 
 & Chromatic     & 3.143 & $-1.057$ & 2.111 & 20.9 \\
 & Simulation     & 3.623 & $-0.577$ & 2.975 & 47.4 \\
 & Ideal achromatic & 3.367 & $-0.833$ & 2.399 & 22.8 \\
\bottomrule
\end{tabular}
\end{table}

\newpage 
\begin{figure}[h!]
    \centering
    \includegraphics[width=0.8\linewidth]{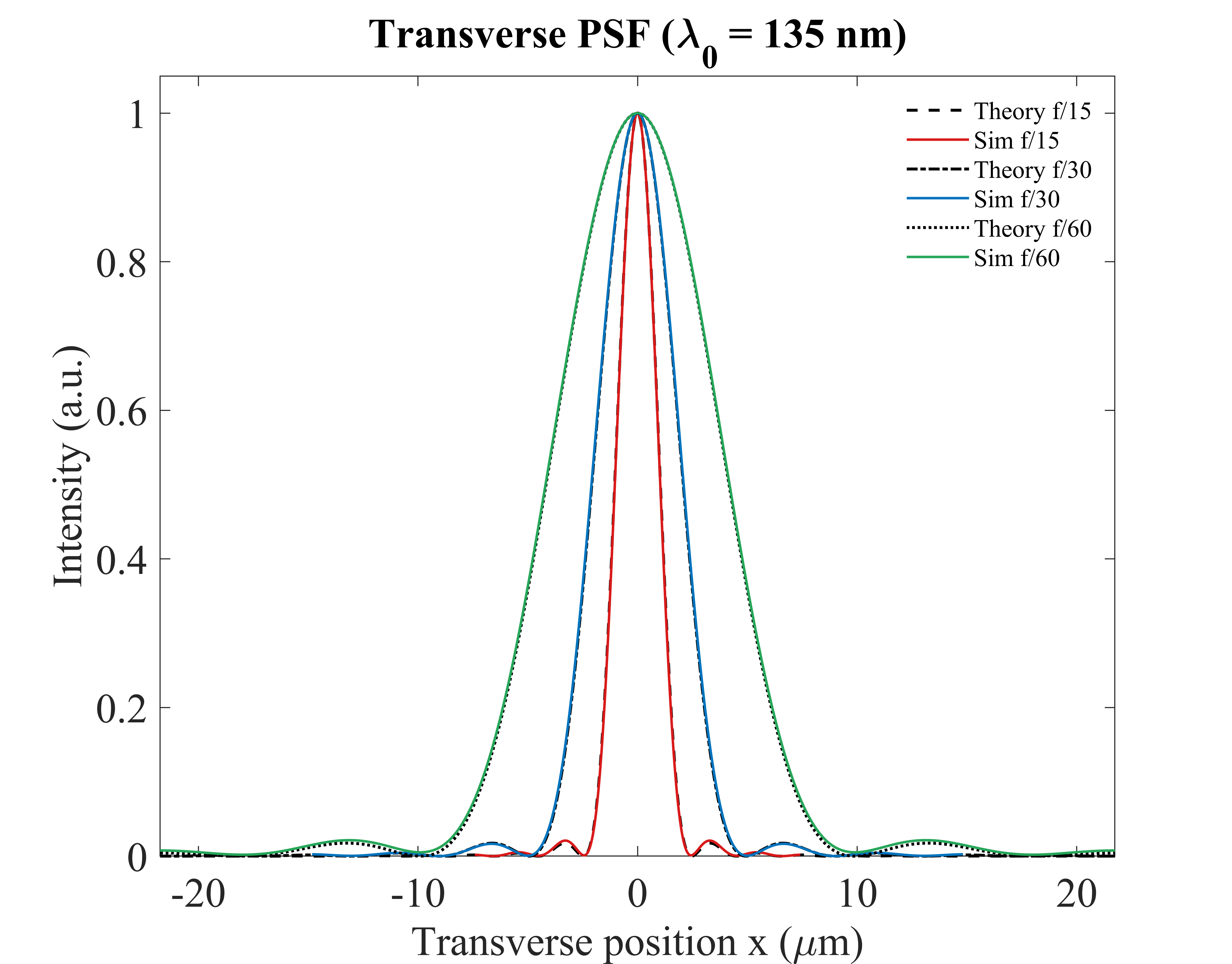}
    \caption{\small Transverse (x) PSFs for the three achromatic metalenses at the central wavelength of 135 nm.}
    \label{fig:S4}
\end{figure}

\section{Physical and mechanical analysis of the suspended membrane}

To ensure structural integrity and optical functionality of the double-layer architecture, the mechanical deflection, release thermodynamics, and residual stress state of the top $\mathrm{MgF}_2$ membrane were evaluated. The preliminary results account for uniform layers, and are provided as a baseline for further analysis, which shall include volume fill factors for the nano-holes.

\subsection{Flexural rigidity}
The mechanical response of the suspended circular membrane ($R = 45~\mu\text{m}$, thickness $t = 134~\text{nm}$) anchored at its perimeter can be evaluated by its flexural rigidity, $D_R$:
\begin{equation}
D_R = \frac{E_{\text{film}} t^3}{12(1 - \nu^2)} \approx 1.4 \times 10^{-11}~\text{N}\cdot\text{m}
\end{equation}
where $E_{\text{film}}$ and $\nu$ represent the Young's modulus and Poisson's ratio characteristic of thin films of thicknesses below 200 nm. 
Under its own weight, the uniform load for bulk $\mathrm{MgF}_2$ is $q_{\text{g}} = \rho g t \approx 4.18 \times 10^{-3}~\text{N/m}^2$. For a clamped circular plate, the maximum downward center deflection $w_{\text{grav}}$ is given by:
\begin{equation}
w_{\text{grav}} = \frac{q_{\text{g}} R^4}{64 D_R} \approx 19~\text{pm}
\end{equation}
Because $w_{\text{grav}} \ll 54~\text{nm}$, gravitational sag remains physically negligible.

\subsection{Capillary Forces and Stiction Prevention}
During wet sacrificial layer release, liquid evacuation under ambient conditions forms a liquid-vapor meniscus in the $d = 54~\text{nm}$ gap \cite{maboudian1997critical}. The resulting capillary pressure $P_{\text{cap}}$ pulling the membrane downward is:
\begin{equation}
P_{\text{cap}} = \frac{2 \gamma \cos\theta}{d} \approx 2.67~\text{MPa}
\end{equation}
where $\gamma \approx 0.072~\text{N/m}$ is the surface tension of water and $\theta \approx 0^\circ$ is the contact angle. Conversely, the uniform mechanical pressure $P_{\text{collapse}}$ required to cause a full $54~\text{nm}$ central deflection to the underlying substrate is:
\begin{equation}
P_{\text{collapse}} = \frac{64 D_R d}{R^4} \approx 11.9~\text{Pa}
\end{equation}
Because $P_{\text{cap}} \gg P_{\text{collapse}}$, unassisted drying pulls the membrane into contact with the substrate, leading to irreversible stiction driven by van der Waals forces. Supercritical $\mathrm{CO}_2$ drying (CPD) could bypass the liquid-vapor phase boundary ($\gamma = 0$), eliminating capillary pressure and allowing successful membrane release \cite{srinivasan1998alkyltrichlorosilane}.

\subsection{Residual Stress Control and Buckling Mechanics}

The planarity of the released membrane is dictated by the residual stress $\sigma_0$ introduced during thin-film growth. For a clamped circular disk, the critical compressive buckling stress $\sigma_{\text{cr}}$ is:
\begin{equation}
\sigma_{\text{cr}} = \frac{14.68 D_R}{t R^2} \approx 0.76~\text{MPa}
\end{equation}
If $\sigma_0$ is compressive ($\sigma_0 < -\sigma_{\text{cr}}$), as commonly observed in e-beam depositions, the membrane undergoes immediate out-of-plane buckling upon sacrificial release, yielding deflections $w_0 = 2t \sqrt{(|\sigma_0| - \sigma_{\text{cr}})/\sigma_{\text{cr}}} \gg 54~\text{nm}$ that collapse the air cavity, unless high temperatures aid in the deposition \cite{flory2000characterization}.

However, to prevent buckling without damaging the polymer resist, the thermal budget during $\mathrm{MgF}_2$ deposition must be kept below the glass transition temperature of the resist ($T_{\text{sub}} \le 100\text{-}120^\circ\text{C}$). This prevents reflow and thermal cross-linking, which degrade the $12~\text{nm}$ features and inhibit lift-off. Low-temperature ALD naturally builds an intrinsic tensile stress ($\sigma_0 \approx 100 \;\text{MPa}$) such that after the spacer is removed, this built-in tension acts as a stabilizing force for inter-surface Casimir and van der Waals interactions, helping to preserve a flat $54~\text{nm}$ gap.

\section{Possible fabrication workflow}

The physical realization of the designed double-layer achromatic metalens requires a dedicated nanofabrication protocol; given the unit cell pitch of $ 120~\text{nm}$ and  the maximum ellipse radius, $R_{\max} = 54~\text{nm}$, the calculated minimum edge-to-edge gap between two adjacent meta-atoms is $g_{\min} = 12~\text{nm}$. This small spacing falls below the typical grain size of e-beam deposited  $\mathrm{MgF}_2$, i.e. $30 - 50~\text{nm}$.
This would imply to work in the sub-grain regime, where local grain boundary grooving and line-edge roughness up to $\sim 3\text{--}5~\text{nm}$ may affect the final structure.
To mitigate these effects, ion-assisted deposition is a promising candidate for nanophotnic devices operating at wavelengths above $200~\mathrm{nm}$, as it proves effective but introduces sub-stoichiometric defect centers that degrade transmission at shorter wavelengths (DUV/FUV)\cite{dumas2002}. To preserve the optical response below $200~\mathrm{nm}$, and suppress scattering by maintaining sub-15 nm grain sizes, a $134~\mathrm{nm}$-thick $\mathrm{MgF}_2$ layer could be deposited via Atomic Layer Deposition (ALD) \cite{hennessy2014}. This process could combine fine grain sizes ($\sim 10\text{--}20~\mathrm{nm}$), smooth surface topography, and precise void-free conformal filling across narrow $12~\mathrm{nm}$ gaps, without inducing defect-related sub-$200~\mathrm{nm}$ absorption.

Additionally, inductively coupled plasma reactive-ion etching (ICP-RIE) does not apply to $\mathrm{MgF}_2$ due to the formation of non-volatile reaction byproducts that cause immediate etch-stop \cite{donnelly2013plasma}. Physical Argon ion milling ($\mathrm{Ar}^+$ IBE), which could be considered as a feasible option, suffers from poor selectivity, sidewall re-deposition, and erosion of critical sub-15~nm inter-hole walls \cite{lee1979microstructure, quijada2018ebeam}. Therefore, an additive strategy can be adopted to directly pattern the $134~\text{nm}$ thick $\mathrm{MgF}_2$ nanostructures without dry etching:

\begin{enumerate}
    \item \textbf{First-layer resist mask:} a positive e-beam resist could be spin-coated onto the substrate and patterned via EBL to define the initial resist pillar array.

    \item \textbf{Bottom $\mathrm{MgF}_2$ layer deposition and lift-off:} an $\mathrm{MgF}_2$ film would be conformally deposited via low-temperature ALD. Excess material could be uniformly milled back, followed by careful removal of the resist to form the bottom nano-hole matrix.

    \item \textbf{Sacrificial spacer definition:} a temporary germanium ($\mathrm{Ge}$) spacer layer could be defined over the active area using photolithography and angled evaporation to cap the bottom nano-holes without completely filling them.

    \item \textbf{Second-layer patterning and anchoring:} the EBL and ALD sequence could be repeated above the spacer to form the upper $\mathrm{MgF}_2$ layer, aligned to the lower features and anchoring it directly to the surrounding area of the first layer.

    \item \textbf{Sacrificial release and drying:} chemical dissolution of the resist and the underlying $\mathrm{Ge}$ spacer would release the suspended structure, ideally followed by supercritical $\mathrm{CO}_2$ drying to prevent capillary collapse.
\end{enumerate}
\printbibliography